\documentclass[sigconf]{acmart}

\usepackage[colorinlistoftodos,prependcaption,textsize=tiny]{todonotes}
\usepackage{lipsum}
\usepackage{bbm}
\usepackage{arydshln}
\usepackage{amsmath}
\usepackage{soul,comment}

\AtBeginDocument{%
  \providecommand\BibTeX{{%
    \normalfont B\kern-0.5em{\scshape i\kern-0.25em b}\kern-0.8em\TeX}}}

\setcopyright{acmcopyright}
\copyrightyear{2021}
\acmYear{2021}
\acmDOI{10.1145/1122445.1122456}

\acmConference[Woodstock '18]{Woodstock '18: ACM Symposium on Neural
  Gaze Detection}{June 03--05, 2018}{Woodstock, NY}
\acmBooktitle{Woodstock '18: ACM Symposium on Neural Gaze Detection,
  June 03--05, 2018, Woodstock, NY}
\acmPrice{15.00}
\acmISBN{978-1-4503-XXXX-X/18/06}

\usepackage{booktabs,tabularx,array}
\usepackage{enumitem}

\newcommand{\framework}{\textsc{HCEA}}

\begin{document}

\title{Closing the AI Trust Gap: An End-to-End Framework for Human-Centred Evaluation and Assurance}

\author{Jiaee Cheong}
\affiliation{%
  \institution{Harvard University, MIT,\\ 
  University of Cambridge}
  \city{Cambridge}
  \state{Massachusetts}
  \country{USA}
}
\email{jiaee@mit.edu}

\author{Farah Nanji}
\affiliation{%
  \institution{University of Cambridge}
  \city{Cambridge}
  \country{UK}
}

\author{Catherine Feldmen}
\affiliation{%
  \institution{Digital Trust Council}
  \city{Cambridge}
  \state{Massachusetts}
  \country{USA}
}

\renewcommand{\shortauthors}{Cheong et al.}

\begin{abstract}

Responsible artificial intelligence (AI) has established
extensive practices for risk management, model evaluation,
and organizational governance.
Yet these practices do not necessarily establish whether
deployed AI systems realize their intended benefits or
produce trustworthy outcomes for the people they affect.
We characterize this \emph{AI trust gap} as a disconnect
between responsible AI practices, independently verifiable
evidence of sociotechnical outcomes, and credible mechanisms
for communicating and certifying trustworthiness.
Through a qualitative comparison of ten existing AI
governance and assurance instruments, we identify
persistent gaps in human-centred outcome evaluation,
lifecycle assessment, and independent verification.
To address these gaps, we propose \framework{}
(Human-Centred Evaluation and Assurance), an end-to-end
framework integrating technical evaluation, stakeholder
participation, and evidence-based assurance.
\framework{} comprises six iterative stages:
Contextualize, Engage, Operationalize, Evaluate,
Assure, and Monitor, and five complementary evaluation
dimensions spanning technical properties, human agency,
institutional context, human outcomes, and longitudinal
performance.
We introduce a claim-based evidence model,
construct-to-evidence traceability, evidence-maturity
levels, and structured assurance documentation to
support transparent, context-sensitive, and independently
verifiable trustworthiness claims.
By connecting rigorous human-centred evaluation with
independent assurance, \framework{} provides a
methodological foundation for third-party AI certification,
supporting credible communication and comparison of
trustworthiness claims against specified requirements,
and their continuous reassessment as deployment
contexts evolve.

\end{abstract}


\maketitle

\section{Introduction}

Responsible AI has developed a substantial body of governance principles \cite{lu2024responsible,wang2026governance}, technical tests \cite{kuzucu2024uncertainty}, 
documentation practices \cite{lee2026responsible}, 
and risk management instruments intended to mitigate harms associated with AI deployment \cite{raji2020closing,saxena2025ai}. 
These practices are necessary but do not, by themselves, establish whether an AI system achieves its stated purpose for the people and institutions using it. A model may perform well on held-out benchmarks yet become unreliable when embedded in a clinical workflow \cite{wang2026governance}, or a hiring model may satisfy a statistical parity constraint while leaving inequitable institutional decisions unchanged \cite{raji2020closing,zafar2017fairness}. Trustworthiness concerns not only what a model outputs but also its deployment and downstream impact.

This translates into an \emph{AI trust gap} %argument identifies a 
where there exists a 
structural failure to translate responsible AI activity into credible, externally legible evidence of trustworthy outcomes. 
%
%It describes three compounding gaps: a market unable to distinguish substantive assurance from rhetorical claims; evaluation directed toward model outputs rather than deployed sociotechnical systems; and a measurement ecosystem organized around avoiding harm rather than demonstrating benefit. 
%
%Information asymmetry can make credible quality signals valuable \cite{akerlof1970}, but the existence of a signal does not guarantee that it represents socially desirable outcomes. The crucial antecedent question is: \emph{what evidence would justify a claim of trustworthiness in the first place?}
%
We argue that this is fundamentally a human-centred evaluation problem. 
Existing technical evaluations are informative about selected system properties, but their constructs, populations, deployment assumptions, and time horizons are frequently narrower than the claims that organizations make about real-world trustworthiness \cite{khullar2025nurturing,scharowski2025trust}. 
Conversely, organizational governance frameworks can document processes without independently establishing the outcomes of those processes \cite{cihon2021ai}.
A credible assurance regime should connect both while involving those affected by deployment in determining what counts as a meaningful outcome.
Within the context of this work,
\textit{AI assurance} can be understood as the systematic process of
generating, evaluating, and verifying evidence to
establish justified confidence that an AI system
satisfies specified trustworthiness requirements
within its intended sociotechnical context \cite{batarseh2021survey,thomas2025case,khadka2026artificial}.
On the other hand, \textit{AI certification} as the formal attestation \cite{scharowski2023certification,cihon2021ai}
that an AI system, organization, or process conforms to specified requirements under an established certification scheme, typically following an independent third-party assessment.
While assurance establishes the evidentiary basis
for trustworthiness claims, certification translates
such evidence into a formal, externally recognizable
determination of conformity.
Building on a rich body of literature on algorithmic auditing \cite{raji2020closing,solarova2026beyond,gerchick2025auditing}
we propose \framework{} which extends the organizing logic from \emph{process accountability} toward \emph{outcome-oriented human-centred evaluation}, while retaining internal auditing as a complementary source of evidence. The aim is not to replace existing governance instruments or promise a universal measure of trustworthiness, it is to specify how context-specific claims can be formulated, investigated, independently assessed, and revisited over time.
While prior work has articulated the case for
independent AI certification as a response to
the AI trust gap \cite{papakonstantinou2026closing},
the present work focuses on the methodological
question of how human-centred trustworthiness
claims can be operationalized, substantiated
through sociotechnical evidence, and assessed
independently across the deployment lifecycle.

%
%\paragraph{Contributions.} This paper makes three proposed methodological contributions. 
%
%First, we \textbf{reinterpret the trust gap as an evidentiary as well as institutional disconnect} and \textbf{identify requirements} for evaluating deployed sociotechnical outcomes. 
%
%Second, we \textbf{introduce \framework{}}, a six-stage, artifact-producing evaluation workflow and a five-dimensional account of the objects of evaluation. 
%
%Third, we specify construct-to-evidence traceability, an evidence-maturity model, and a claim-based assurance process that distinguishes supported, conditional, insufficient, and contradicted claims. 
%
%We illustrate the framework through two explicitly hypothetical applications. %We do not claim to have empirically validated the framework or demonstrated that certification improves market outcomes.

\vspace{-2mm}\paragraph{Contributions.} 
We \textbf{characterize the AI trust gap} by conducting a comparative analysis of ten representative AI governance and assurance instruments across seven dimensions, identifying their existing capabilities and remaining gaps in human-centred outcome evaluation, lifecycle assessment, and independent verification.
%
%    \item \textbf{Developing a human-centred evaluation framework.}
    We \textbf{develop and introduce Human-Centred Evaluation and Assurance
    (HCEA)}, an end-to-end framework comprising six iterative
    stages that translate stakeholder values and sociotechnical
    requirements into measurable evaluation criteria,
    integrating technical assessments with human-centred
    evaluation of real-world benefits and harms.
%
%    \item \textbf{Operationalizing evidence-based assurance.}
    We \textbf{operationalize evidence-based assurance}
    by proposing a claim-based assurance methodology that
    connects human-centred objectives, evaluation constructs,
    and supporting evidence to independent verification.
    Through construct-to-evidence traceability and
    evidence-maturity assessment, HCEA provides a foundation
    for context-sensitive certification and continuous
    monitoring of trustworthy AI.
%\end{enumerate}
%
The comparative analysis identifies gaps in coverage, not necessarily demonstrated failures of the instruments in practice. Similarly, HCEA is a proposed methodology, it is an operational specification rather than claim that it has already established effective independent certification.

\section{Background and Related Work}

\vspace{-2mm}\paragraph{Model-Centric Technical Evaluation, Algorithmic Auditing and Accountability}
Technical evaluation typically assesses properties such as predictive performance, robustness, privacy, safety, and subgroup disparities \cite{zhong2024agieval}. 
Documentation instruments such as model cards contextualize model behavior, intended use, and limitations \cite{mitchell2019model,crisan2022interactive}. 
Safety benchmarks \cite{ying2026agentsafe,xu2022safebench}
and structured evaluations improve reproducibility but are necessarily bounded by their chosen tasks \cite{zhou2026pai,dwyer2025mindbench}. 
Even technically valid measurements can become misleading when generalized to contexts not represented in evaluation data \cite{ren2024safetywashing}. 
Sociotechnical safety evaluation therefore requires examining the interactions between AI capabilities, deployment conditions, users, and institutions \cite{weidinger2023sociotechnical}.
%
%
%
%\vspace{-2mm}\paragraph{Algorithmic Auditing and Accountability}
%
Work on algorithmic auditing
\cite{gerchick2025auditing}
and accountability \cite{chappidi2025accountability,ojewale2025towards}
have been instrumental towards addressing AI trustworthiness issues.
\citet{raji2020closing} propose an internal audit lifecycle comprising Scoping, Mapping, Artifact Collection, Testing, and Reflection (SMACTR). Their central insight is procedural: auditing becomes actionable when each stage identifies participants, evidence, documentation, and consequential decisions.
%
%The framework draws on practices from aerospace, medical devices, and finance, and proposes an algorithmic design history file to preserve traceability. 
Our framework adopts this operational orientation but shifts the primary unit of evidence from adherence to development principles toward claims about human and societal outcomes.

\vspace{-2mm}\paragraph{Human-Centred and Sociotechnical Evaluation}
Human-centred evaluation examines how people understand, use, contest, and experience systems in context \cite{van2022human,axelsson2025owns,benk2025bridging}.
It requires attention to who is included in evaluation, whose interests define success, how benefits and burdens are distributed, and how system behavior interacts with organizational practice. 
Risk-only or harms-based assessment may marginalize broader democratic and social concerns \cite{novelli2024ai,chan2023harms}. 
Participatory engagement is therefore not merely a recruitment step, it can affect the definition of evaluation constructs, thresholds, and acceptable trade-offs \cite{delgado2023participatory,birhane2022power}. 
Yet participation does not eliminate power asymmetries or resolve disagreements automatically. 
%An evaluation framework must document both whose perspectives were included and whose remain unrepresented.
A human-centred evaluation framework must document
whose perspectives are represented or excluded,
and assess not only the risks and harms associated
with AI deployment, but also whether its intended
benefits are realized, for whom, and under what conditions.

\vspace{-2mm}\paragraph{Independent Assurance and Certification}
The NIST AI Risk Management Framework and the EU AI Act address important aspects of governance, evaluation, and lifecycle obligations \cite{ai2023artificial,act2024eu}. 
%
%Independent certification may help stakeholders interpret technical and organizational evidence, but certification is only as credible as the claim, evaluation procedure, independence safeguards, and monitoring arrangements behind it. 
For example the AIA mandates conformity assessment before market entry, post-market monitoring, and serious-incident reporting and NIST is a voluntary framework that calls for test, evaluation, verification, and validation (TEVV) across the lifecycle. Both, however, rely largely on organizations assessing themselves. Independent assurance and certification thus, may help stakeholders interpret this technical and organizational evidence by reducing the information asymmetries between developers and those who rely on their systems \cite{cihon2021ai}. 
%
%A label without an inspectable scope or evidence base risks becoming a new form of unverified signaling. We therefore distinguish \emph{evaluation} (generating evidence), \emph{assurance} (assessing whether evidence warrants a bounded claim), and \emph{certification} (an institutional communication or recognition mechanism).
%
%
However, certification is only as credible as the claim, evaluation procedure, independence safeguards, and monitoring arrangements behind it \cite{cihon2021ai}. Accordingly, credible certification requires
independent assessment of the supporting evidence,
appropriate verification beyond applicant assertions,
and mechanisms for reassessment as systems and
deployment contexts evolve \cite{cihon2021ai,afroogh2024trust}. 
A label without an inspectable scope or evidence base risks becoming a new form of unverified signaling. 
We therefore distinguish evaluation (testing that generates evidence), assurance (an umbrella term for assessing whether evidence warrants a bounded claim), and certification (an institutional mechanism for communicating or recognizing that claim). 
Each plays a distinct role in AI governance \cite{mukhtorov2025standards,batool2025ai}. 
Assurance and certification in particular are nascent, though recent activity in policy, legislation, standards, and industry suggests they are quickly becoming a focus of AI governance \cite{dsit2025assurance,ferraro2026california,aiuc2026standard}.
%
%}

\begin{comment}

\begin{table*}[t]
\centering

\caption{\textbf{Comparative coverage of existing AI governance and
assurance instruments.} The analysis examines which components
of trustworthy AI assurance are addressed by existing
instruments and where gaps remain.
Abbreviations.
S = Strong coverage;
P = Partial coverage;
-- = No identified coverage.
Impact = real-world impact;
Meas. = measurability;
Assur. = assurance;
Mkt. Sig. = market signaling;
Cred. = credibility;
Legit. = legitimacy.
Ratings represent qualitative coverage of each dimension,
not overall instrument quality or effectiveness.
The instruments differ in purpose and scope.
}
\label{tab:assurance_comparison}
\vspace{-0.3cm}
\small
\setlength{\tabcolsep}{5pt}
\renewcommand{\arraystretch}{1.15}

\begin{tabular}{lccccccc}
\toprule
\textbf{Instrument}
& \textbf{Impact}
& \textbf{Meas.}
& \textbf{Assur.}
& \textbf{Lifecycle}
& \textbf{Mkt. Sig.}
& \textbf{Cred.}
& \textbf{Legit.} \\
\midrule

UNESCO RAM/EIA
& P & S & P & P & -- & S & S \\

OECD AI Principles + DDG
& P & P & P & P & -- & S & P \\

NIST AI RMF
& P & S & P & S & -- & S & P \\

EU AI Act (high-risk)
& P & P & S & S & P & S & P \\

ISO/IEC 42001
& -- & P & S & S & -- & S & P \\

HELM Safety
& -- & S & P & P & -- & P & -- \\

Canada AIA
& P & S & P & P & P & S & P \\

IEEE CertifAIEd
& P & S & S & P & P & S & P \\

Digital Trust Label
& P & S & S & P & S & S & P \\

Corporate RAI toolchains
& P & S & -- & P & -- & P & -- \\

\bottomrule
\end{tabular}

\end{table*}
\end{comment}

%\newpage

%%%%%%%%%%%%%%%%%%%%%%%%%%%%%%%%%%%%%%%%%%%%%%%%
\section{The AI Trust Gap}
\label{sec:trust_gap}

A decade of responsible AI practice and voluntary AI ethics
principles has not produced commensurate public trust.
In the United States, 59\% of the public and 55\% of
surveyed AI experts report little or no confidence in
companies to develop and use AI responsibly
\cite{mcclain2025publicai}.
Recent developments suggest growing recognition
of these limitations.
Benchmarks assessing AI's effects on human wellbeing
have begun to emerge
\cite{humanebench2025,impactbench_2026},
while proposals for independent verification are
entering legislative discussions.
For example, California's SB 813 and AB 1405 and
Connecticut's HB 5222 have been discussed in relation
to independent verification organizations and
AI auditing arrangements
\cite{fathom2026connecticut,ferraro2026california}.
Such initiatives signal growing recognition that
organizational self-attestation and risk-focused
compliance alone are insufficient to establish
trustworthiness, motivating independent, holistic
evaluation of AI's realized benefits and harms
for affected individuals and communities.

Prior work has also characterized the AI trust gap
and argued for independent certification as a means
of establishing credible, externally verifiable
signals of AI trustworthiness
\cite{papakonstantinou2026closing}.
Beyond independent verification, certification
can provide a standardized and externally
recognizable basis for assessing and comparing
AI systems against specified trustworthiness
requirements \cite{iso17000_2020,ntia2024ai}.
By communicating independently assessed conformity
to common criteria, certification can support more
informed procurement, adoption, and oversight
decisions, although comparability remains limited
to the requirements and contexts assessed.
However, neither independent verification nor
certification alone resolves how evidence of
sociotechnical outcomes should be generated,
evaluated, or interpreted.
Prior research has shown that AI functionality
cannot be established through technical claims
alone \cite{raji2022fallacy}, while the societal
benefits and harms of AI depend on how systems
are deployed and embedded within institutional
contexts \cite{narayanan2025normal}.
Moreover, effective third-party auditing requires
institutional mechanisms for accessing evidence,
conducting independent assessments, and acting
on findings \cite{raji2022outsider,birhane2024brokenbus}.
This motivates the need for an operational
methodology that \emph{connects human-centred
evaluation with independent assurance and
evidence-based certification}.
We therefore examine existing AI governance
and assurance instruments to identify their
complementary contributions and remaining
limitations in supporting independently
verifiable evidence of human and societal
outcomes.

\subsection{Analysis of Existing Governance and
Assurance Instruments}
\label{sec:assurance_landscape}

\subsubsection{Scope and Assessment Dimensions}

\begin{comment}

To examine the extent to which existing approaches
address these gaps, we conduct a qualitative comparison
of ten representative AI governance and assurance
instruments.
%
The sample spans international principles and guidance
(UNESCO and OECD), risk management frameworks
(NIST AI RMF), regulation (EU AI Act), organizational
management standards (ISO/IEC 42001), technical
evaluation benchmarks (HELM Safety), public-sector
impact assessment (Canada's Algorithmic Impact
Assessment), certification initiatives (IEEE
CertifAIEd and the Digital Trust Label), and
corporate responsible AI toolchains.
%
These instruments are purposively selected to
represent different approaches to governing,
evaluating, and communicating AI trustworthiness,
rather than to provide an exhaustive inventory.
\end{comment}

We examine the instruments outlined by \citet{papakonstantinou2026closing} across seven dimensions:
\emph{impact}, concerning their attention to
real-world consequences; \emph{measurability},
concerning the availability of assessable criteria;
\emph{assurance}, concerning mechanisms for
verification; \emph{lifecycle coverage}, concerning
the stages of development and deployment addressed;
\emph{market signaling}, concerning the communication
of evaluation results; \emph{credibility}, concerning
the evidentiary and institutional basis of claims;
and \emph{legitimacy}, concerning stakeholder
representation and accountability.
The purpose is not to rank instruments against a
single definition of trustworthiness, but to identify
their respective contributions and the assurance
requirements that remain insufficiently addressed.
Because the instruments differ in purpose, scope,
and legal status, limited coverage of a dimension
does not necessarily constitute a failure of an
instrument's stated objectives.

\begin{comment}

\paragraph{Assessment procedure.}
We assess each instrument according to the extent to
which its published specifications %explicitly 
address the seven dimensions defined above.
%
We distinguish three levels of coverage:
\emph{Strong} (S), where the instrument provides
explicit and substantive mechanisms addressing
the dimension; \emph{Partial} (P), where the
dimension is acknowledged or addressed through
limited mechanisms; and \emph{No identified
coverage} (--), where no sufficiently explicit
mechanism is identified in the reviewed materials.
%
These ratings characterize documented provisions
rather than their implementation, effectiveness,
or adoption in practice.
%
They are not intended as a composite measure of
instrument quality, and the absence of identified
coverage %should not be interpreted as 
is not evidence
that the instrument fails to achieve its stated
objectives.

\end{comment}

\subsubsection{Existing Coverage and Remaining Gaps}

Our comparison suggests that existing instruments
provide substantial, but unevenly distributed,
components of trustworthy AI assurance.
International principles establish normative
expectations for responsible development and use.
Risk management frameworks and organizational
standards support the identification, documentation,
and management of AI-related risks.
Regulatory instruments establish obligations for
specified systems and deployment contexts, while
technical benchmarks provide standardized methods
for measuring selected model properties.
Certification and labeling initiatives further
demonstrate mechanisms for communicating assessments
to external stakeholders.
%
%The comparison also 
We further
identify three
limitations relevant to human-centred assurance.

\vspace{2mm}
\noindent
\textbf{Limitation 1: Limited evidence of realized human outcomes.}
Existing instruments place differing emphasis on
technical properties, governance processes, and
potential impacts, but generally provide less
developed mechanisms for demonstrating whether
deployed systems realize their intended benefits
for affected populations \cite{impactbench_2026}.
In particular, \textit{evidence that an organization has identified risks or implemented responsible AI
processes is not equivalent to evidence that
deployment has improved human or societal outcomes}.
This limitation reflects the broader distinction
between intended, embodied, and realized values
identified in value-sensitive AI research
\cite{sadek2024designing}.

\vspace{2mm}
\noindent
\textbf{Limitation 2: Fragmented sociotechnical and lifecycle
evaluation.}
Governance, technical testing, and deployment
monitoring are addressed through different
instruments, often with \textit{different units of analysis and evidentiary requirements}.
Consequently, evidence generated during model
development may not adequately characterize
performance within the organizational, social,
and institutional conditions of deployment.
Similarly, the presence of monitoring requirements
does not necessarily ensure that longitudinal
human outcomes, stakeholder experiences, or
distributional impacts are systematically assessed.
A further challenge is \textit{maintaining traceability
between stakeholder concerns identified during
design and the outcomes observed after deployment}.

\vspace{2mm}
\noindent
\textbf{Limitation 3: Limited integration of evidence into
independent assurance.}
Existing instruments provide mechanisms for
documentation, assessment, certification, or
external accountability, but these components
are not consistently integrated into a common
method for substantiating context-specific
trustworthiness claims.
In particular, 
there remains a need to specify
(i) which claims are being assessed, 
(ii) what evidence is sufficient to support them, (iii) whose outcomes
are represented, and 
(iv) how uncertainty and
unresolved risks should affect assurance
determinations.
Without such traceability, market-facing signals
risk obscuring important differences in the
scope and strength of supporting evidence.

These limitations identify three
requirements for an integrated human-centred
assurance methodology: (i) stakeholder-informed
operationalization of trustworthiness claims;
(ii) sociotechnical and longitudinal evaluation
of realized benefits and harms; and
(iii) traceable evidence supporting independent,
context-specific assurance determinations.
These requirements motivate the more detailed
design principles developed in Section~3.3.

\subsection{Lessons from Adjacent Sectors}
\label{sec:adjacent_sectors}

Established assurance practices in other sectors
offer useful lessons for addressing these gaps,
although their mechanisms cannot be transferred
to AI without accounting for differences in
deployment contexts, system adaptability, and
the distribution of impacts.

\vspace{-2mm}
\paragraph{Healthcare: evidence maturity and
post-market evaluation.}
Healthcare distinguishes among forms and
strengths of evidence supporting claims about
interventions \cite{evans2003hierarchy}, while post-market surveillance
provides mechanisms for identifying adverse
effects after deployment \cite{west2002systems}.
This suggests that AI assurance should distinguish
between documented intentions, controlled
evaluation results, evidence from representative
deployment settings, and longitudinal evidence
of realized outcomes.
Importantly, the maturity of evidence should
not be conflated with the desirability of the
outcomes it demonstrates.

\vspace{-2mm}
\paragraph{Sustainability: multidimensional
assessment and communication.}
Sustainability certification systems illustrate
how multidimensional assessments can be translated
into recognizable signals for external stakeholders \cite{sanchez2019green, wangel2016certification}.
However, aggregating heterogeneous criteria
into a single rating may obscure material
trade-offs or allow strong performance on one
dimension to compensate for unacceptable
deficiencies on another \cite{sanchez2019green,troster2018success}.
For AI, this motivates context-specific assurance
claims that communicate evidence and limitations
without assuming that all dimensions of
trustworthiness are interchangeable.

\vspace{-2mm}
\paragraph{Information security: independent
verification and institutional incentives.}
Information-security assurance demonstrates
how independent assessments can become
institutionally valuable when incorporated into
procurement and organizational oversight \cite{cherdantseva2013reference,bozkus2018cyber}.
The relevant lesson is that evaluation evidence
must be sufficiently standardized, documented,
and reviewable to support external decisions \cite{ahmad2019security}.
Nevertheless, certification alone cannot
guarantee trustworthy outcomes, particularly
when system behaviour or deployment conditions
change after assessment.

These lessons are consistent with prior work
on algorithmic auditing \cite{raji2020closing,gerchick2025auditing,ojewale2025towards}.
%
%Raji et al.\ draw on practices from aerospace, medical devices, and financial auditing to propose an end-to-end internal auditing framework emphasizing traceability, documentation, testing, and reflection \cite{raji2020closing}.
%
Our approach extends this procedural emphasis
toward the independent assessment of human-centred
outcome evidence, while retaining the need for
documented decisions, explicit responsibilities,
and continuing evaluation.

%%%%%%%%%%%%%%%%%%%%%%%%%%%%%%%%%%%%%%%%%%%%%%%%

%%%%%%%%%%%%%%%%%%%%%%%%%%%%%%%%%%%%%%%%%%%%%%%%
\subsection{Implications for Human-Centred
Evaluation and Assurance}
\label{sec:assurance_requirements}

The preceding analysis motivates five requirements (R)
for an integrated human-centred evaluation and
assurance methodology.

\vspace{-3mm}\paragraph{R1: Contextualize the unit of evaluation.}
Trustworthiness claims should specify the AI
system, intended use, deployment environment,
affected populations, and relevant time horizon.
Evaluation must account for the sociotechnical
conditions under which outcomes arise, rather
than treating model performance as sufficient
evidence of system-level trustworthiness.

\vspace{-3mm}\paragraph{R2: Operationalize stakeholder-defined
values and outcomes.}
Evaluation criteria should reflect both applicable
normative requirements and the situated values,
needs, and experiences of affected stakeholders.
The framework must provide a traceable connection
between human-centred objectives, evaluation
constructs, measurable indicators, and the
evidence used to support assurance claims.

\vspace{-3mm}\paragraph{R3: Evaluate benefits and harms
through complementary methods.}
Technical benchmarks should be combined with
appropriate human studies, sociotechnical
assessment, and outcome measurement.
Evaluation should examine both risk mitigation
and demonstrated benefit, including the
distribution of outcomes across affected groups.
Positive outcomes must not automatically
compensate for violations of fundamental
safeguards or unacceptable risks.

\vspace{-2mm}\paragraph{R4: Establish independent and
evidence-based assurance.}
Assurance determinations should be grounded
in reviewable evidence with explicit provenance,
coverage, uncertainty, and limitations.
Independent assessors should be able to
distinguish evidence supporting a claim from
insufficient evidence and evidence contradicting
that claim.
The resulting assurance statements should
remain specific to the evaluated system,
population, and deployment context.

\vspace{-2mm}\paragraph{R5: Support longitudinal assessment
and reassessment.}
Trustworthiness cannot be assumed to remain
constant following an initial evaluation.
The framework should therefore support
monitoring of system behaviour and human
outcomes, stakeholder feedback, incident
reporting, and reassessment when models,
workflows, populations, or deployment
conditions change.

\begin{figure*}[t]
    \centering   \includegraphics[width=0.98\textwidth]{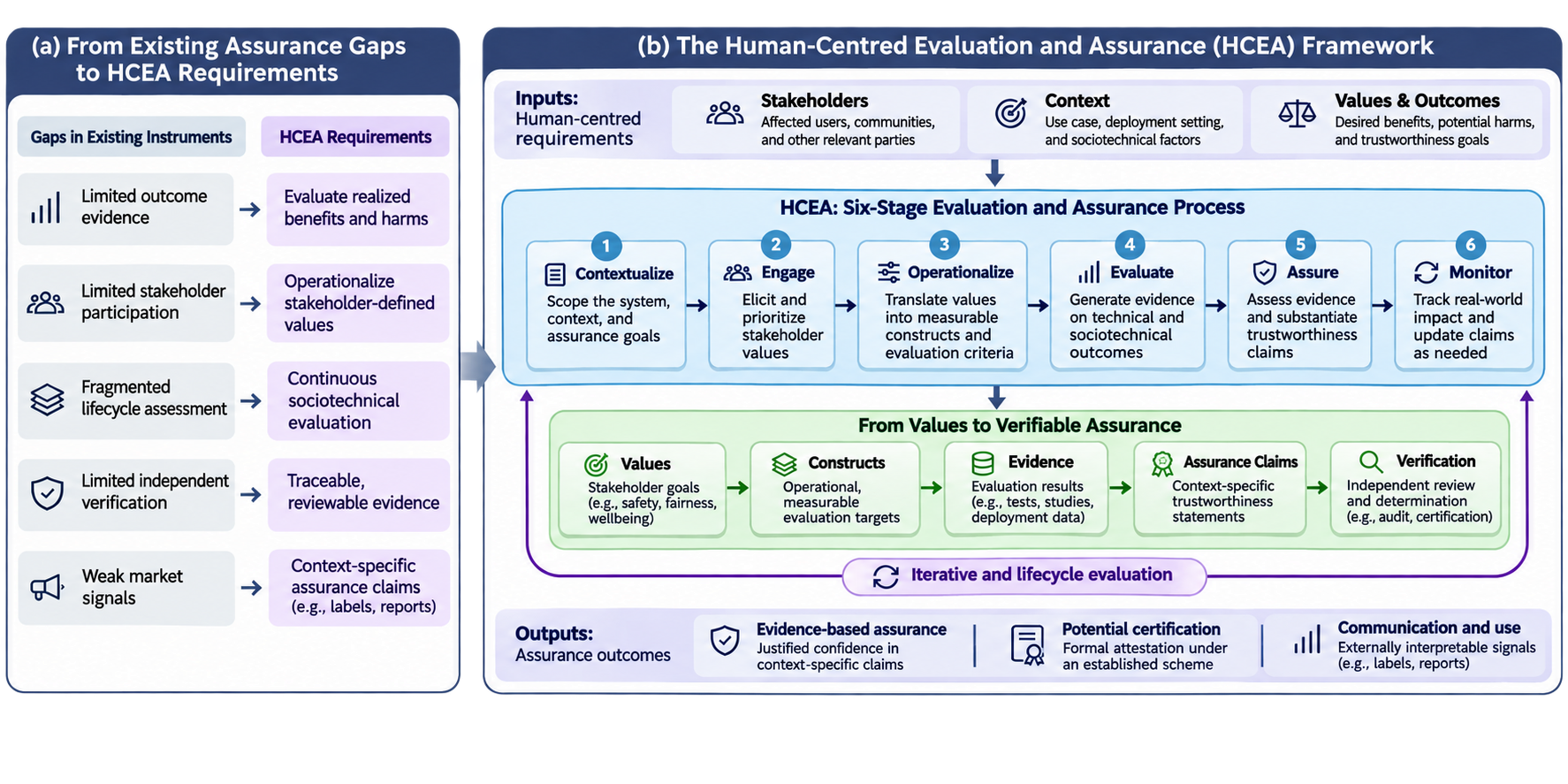}
    \vspace{-1cm}
    
\caption{
\textbf{Overview of the six-stage \framework{} methodology.}
\textbf{S1: Contextualize} defines the AI system, deployment
context, affected populations, and assurance objectives.
\textbf{S2: Engage} involves stakeholders in identifying
and prioritizing relevant values, needs, and outcomes.
\textbf{S3: Operationalize} translates stakeholder-defined
values into measurable constructs, indicators, and
evaluation criteria.
\textbf{S4: Evaluate} generates technical and sociotechnical
evidence of system performance, benefits, and harms.
\textbf{S5: Assure} assesses the evidence and substantiates
context-specific trustworthiness claims to support
independent verification and certification.
\textbf{S6: Monitor} tracks real-world outcomes and
system changes to support continuous evaluation,
reassessment, and ongoing assurance.
}
    \label{fig:overview}
    \vspace{-0.5cm}
\end{figure*}

These requirements establish the basis for
\emph{Human-Centred Evaluation and Assurance}
(HCEA), introduced in the following section.
HCEA is designed to integrate existing governance
and technical evaluation mechanisms into an
end-to-end process for generating, assessing,
and maintaining evidence of trustworthy
outcomes for the people affected by AI systems.

\section{HCEA: An End-to-End Human-Centred Evaluation Framework}

\framework{} (Figure \ref{fig:overview}) is intended for a specified AI-enabled product, service, or decision process. The object of evaluation is the \emph{deployed sociotechnical system}: model components, interfaces, users, operational workflows, organizational controls, and the surrounding population and environment. Its stages are iterative; a negative finding at any stage can require redefining the intended use, collecting additional evidence, redesigning the system, or withholding deployment. Table~\ref{tab:stages} specifies the minimum proposed artifacts.

\subsection{Scope and Design Principles}

%\hl{Jiaee WIP adding figures}

\paragraph{Stage 1: Contextualize}
Evaluation begins with an explicit account of the intended use, deployment setting, decision authority, and relevant alternatives. 
The team identifies \textit{who can access the system}, \textit{who may be excluded}, \textit{what decisions it influences}, and what harms or benefits are plausible. An AI system used to support clinicians is not equivalent to the same model used for autonomous patient triage. The output is a context specification with boundaries for any future claim. It should also identify situations in which \emph{not deploying} the system is the appropriate comparator.

\vspace{-2mm}\paragraph{Stage 2: Engage}
The evaluator identifies directly affected people, indirectly affected communities, domain experts, deployers, frontline workers, and oversight bodies. Engagement can combine interviews, deliberative workshops, accessibility testing, surveys, and community review. Recruitment should be sensitive to structural vulnerability and avoid treating a small convenience sample as representative of an entire population. Evaluators record which participants shaped which criteria, how participants were compensated or supported, where disagreements persisted, and what constraints limited participation. Engagement is a substantive input to measurement design, not a substitute for rights protections or technical testing.

\begin{table*}[t]
\caption{\textbf{Proposed HCEA stages, questions, activities, and auditable artifacts.} The stages are \textbf{iterative} and may be \textbf{scaled} according to \textit{deployment risk} and \textit{evidence needs}.}
\label{tab:stages}
\small
\begin{tabularx}{\textwidth}{@{}p{1.90cm}p{2.7cm}X p{4.15cm}@{}}
\toprule
\textbf{Stage} & \textbf{Core question} & \textbf{Principal activities} & \textbf{Required artifacts} \\
\midrule
1. Contextualize & What is the system meant to achieve, and where? & Specify intended use, alternatives, decision pathway, affected populations, and foreseeable misuse. & System and context specification; initial impact assessment. \\
2. Engage & Whose perspectives define acceptable outcomes? & Map stakeholders, identify power asymmetries, consult affected groups, and document disagreement. & Stakeholder map; engagement record; contested-priorities log. \\
3. Operationalize & What evidence could substantiate the claims? & Define constructs, indicators, populations, thresholds, baselines, uncertainty, and evaluation designs. & Claim register; construct-to-metric map; preregistered protocol where feasible. \\
4. Evaluate & How does the system perform and affect people? & Conduct technical tests, human studies, workflow evaluation, subgroup analysis, and outcome studies. & Test results; human-centred impact assessment; evidence dossier. \\
5. Assure & What claims does the evidence warrant? & Independently assess validity, coverage, independence, uncertainty, and non-compensatory safeguards. & Evidence appraisal; qualified assurance determination; public-facing summary. \\
6. Monitor & Do the claims remain warranted over time? & Track incidents, distribution shift, outcome changes, stakeholder feedback, and reassessment triggers. & Monitoring plan; incident log; updated assurance record. \\
\bottomrule
\end{tabularx}
    \vspace{-0.5cm}
\end{table*}

\vspace{-2mm}\paragraph{Stage 3: Operationalize}
Human-centred objectives such as ``equitable access'' or ``meaningful oversight'' must be converted into assessable constructs without pretending that the constructs are value-neutral. For each proposed claim, the evaluation protocol records the intended construct, observable indicators, measurement instruments, subgroup coverage, baseline or counterfactual, decision thresholds, and limitations. The protocol should distinguish \emph{model properties} (e.g., error rates), \emph{interaction properties} (e.g., user comprehension), and \emph{outcomes} (e.g., completed access to an appropriate service). Where feasible, thresholds and analysis plans should be set before testing to reduce post-hoc justification.

\vspace{-2mm}\paragraph{Stage 4: Evaluate}
Evaluation \textit{triangulates evidence from technical tests, human-subject research, organizational observation, and deployment outcome data}. Technical testing can assess performance, robustness, privacy, and subgroup disparities. Human studies can examine usability, accessibility, calibrated reliance, comprehension, and contestability. Workflow analyses can reveal how organizational practices amplify or mitigate errors. Outcome studies can investigate benefits, harms, and distributional effects against an appropriate baseline. Methods should be proportionate to the claim: a short usability test may support a limited interaction claim but cannot substantiate long-term improvements in wellbeing. Evaluators should record adverse and null findings as carefully as favorable ones.

\vspace{-2mm}\paragraph{Stage 5: Assure}
An assessor independent of the system developer and deployer reviews the claims, evaluation design, evidence provenance, coverage, uncertainties, and outstanding risks. The assessor distinguishes a claim supported by credible evidence from a claim for which no adequate evidence has been collected. High-severity safety failures, rights violations, or mandatory regulatory nonconformities cannot be offset by improvements in unrelated benefit metrics. An assurance decision therefore identifies the scope and conditions of each supported claim rather than computing a universal trustworthiness score. Independence requires disclosure of funding, access arrangements, conflicts of interest, and appeals procedures.

\vspace{-2mm}\paragraph{Stage 6: Monitor}
Because AI systems and deployment contexts evolve, assurance is time-bounded. Monitoring tracks distribution changes, technical regressions, incident patterns, user feedback, outcome disparities, and material workflow changes. Triggers for reassessment can include a model update, expansion to a new population, evidence of a serious incident, or a change in decision authority. A monitoring plan specifies responsibilities, reporting frequency, data minimization, and procedures for pausing or withdrawing an assurance claim \cite{wilkinson2016fair}.
Monitoring should include avenues for affected people to report harms and contest outcomes.

%\hl{thinking of grounding it further on other more mature field, e.g we can talk about data requirement principles from a recommender-system perspective etc.}
%%%%%%%%%%%%%%%%%%%%%%%%%%%%%%%%%%%%%%%%%%%%%%%%%%%%%%%%%%%%%%%%%

\subsection{Operationalizing Human-Centred Assurance}
\subsubsection{Five Evaluation Dimensions}
The six stages describe \emph{how} evaluation is performed. Five dimensions describe \emph{what} must be considered. Table~\ref{tab:dimensions} gives illustrative constructs. The list is not intended as a universal fixed metric set.
\begin{table}[t]
\caption{Five proposed dimensions of human-centred evaluation.}
\vspace{-3mm}
\label{tab:dimensions}
\small
\begin{tabularx}{\columnwidth}{@{}p{4cm}X@{}}
\toprule
\textbf{Dimension} & \textbf{Illustrative constructs and evidence} \\
\midrule
Technical trustworthiness & Reliability, robustness, fairness, privacy, safety, and uncertainty under relevant conditions. \\
Human agency and experience & Accessibility, autonomy, usability, comprehension, appropriate reliance, and contestability. \\
Sociotechnical accountability & Workflow fit, organizational safeguards, human oversight, responsibility, and redress. \\
Human and societal outcomes & Benefit, harm, access, wellbeing, equity, and distributional consequences relative to alternatives. \\
Longitudinal trustworthiness & Drift, cumulative effects, incidents, responsiveness, and continuing contextual validity. \\
\bottomrule
\end{tabularx}
\vspace{-5mm}
\end{table}
A technical evaluation is necessary for many claims but insufficient for conclusions about human outcomes. 
Conversely, favorable outcomes do not excuse non-negotiable rights or safety failures. The framework therefore combines evidence across dimensions
without assuming compensability \cite{Cheong2026CALM, Bilsel2026Learning, Akbas2026WMTrust}.

\subsubsection{Claim-Based Evidence Model}
We define a proposed assurance claim as
\begin{equation}
C=(S,U,P,O,T),
\end{equation}
where $S$ identifies the evaluated system and version, $U$ the intended use and context, $P$ the affected population, $O$ the asserted property or outcome, and $T$ the time period for which the claim is made. The supporting evidence set is
\begin{equation}
E_C=\{e_1,e_2,\ldots,e_n\},
\end{equation}
where each $e_i$ includes its source, collection procedure, target construct, population coverage, measurement uncertainty, and limitations. Let $\mathcal{R}$ denote applicable legal, ethical, and domain-specific assurance requirements. We define the assessor's determination as
\begin{equation}
\mathcal{A}(C,E_C,\mathcal{R})\in
\left\{\begin{array}{l}
\text{Supported},\ \text{Conditional},\\
\text{Insufficient},\ \text{Not supported}.
\end{array}\right.
\end{equation}
This notation specifies the \emph{structure} of an assessment, not a calibrated statistical classifier. ``Insufficient'' means the evidence cannot warrant a conclusion; ``Not supported'' means available evidence contradicts the claim or demonstrates failure of a required condition. ``Conditional'' means support is restricted by explicit constraints or pending safeguards. Assessors must explain the evidentiary basis for each determination.

\vspace{-2mm}\paragraph{Assurance decision criteria.}
For each claim, the assessor evaluates
(i) \emph{construct validity}, whether the
selected measures adequately represent the
asserted property or outcome;
(ii) \emph{evidentiary adequacy}, whether the
evaluation design, population coverage,
comparison baseline, and uncertainty support
the claim;
(iii) \emph{independence and provenance},
whether the evidence is sufficiently traceable
and independently reviewable;
(iv) \emph{consistency}, whether contradictory
or adverse findings materially undermine the
claim; and
(v) \emph{applicable safeguards}, whether
mandatory requirements and non-compensatory
constraints are satisfied.
A claim is \emph{Supported} when the evidence
adequately substantiates it within its specified
scope and applicable safeguards are satisfied.
It is \emph{Conditional} when support depends
on explicit, enforceable restrictions or
safeguards, which must be disclosed and
verified before the corresponding claim is
relied upon.
It is \emph{Insufficient} when available
evidence does not permit a justified
determination, and \emph{Not supported}
when credible findings contradict the claim
or demonstrate failure of a required condition.
Assessors document their rationale, unresolved
uncertainties, and any evidence needed for
reassessment.

\subsubsection{Construct-to-Evidence Traceability}
A central proposed artifact is a \textbf{traceability chain:}
\begin{equation}
\text{Objective}\rightarrow\text{Construct}\rightarrow\text{Measure}
\rightarrow\text{Evidence}\rightarrow\text{Claim}.
\end{equation}
For example, a claim that a service ``improves access'' should identify what access means to affected stakeholders, whether it is measured by availability, successful use, or completed referral, what comparison is relevant, and which populations are represented. 
Every link should be reviewable. Missing links are recorded as evidence gaps rather than filled by plausible assumptions. This extends the audit traceability principle \cite{raji2020closing,kroll2021outlining} from development records to human-centred outcome claims \cite{bason2017leading}.

\subsubsection{Evidence Maturity Is Not Trustworthiness}

We propose a descriptive five-level evidence
maturity taxonomy:
\emph{E0} (asserted, without independently
assessed evidence);
\emph{E1} (documented governance and selected
technical results);
\emph{E2} (structured human evaluation);
\emph{E3} (representative context validation);
and \emph{E4} (repeated or longitudinal
outcome evidence).
These levels describe the types and contextual
coverage of evidence available for a particular
claim, rather than a universal hierarchy of
evidentiary quality or system trustworthiness.
In particular, the probative value of evidence
depends on its construct validity, methodological
rigor, representativeness, uncertainty, and
relevance to the claim.
A rigorous controlled evaluation may provide
stronger causal evidence for a specific benefit
than an observational longitudinal study,
despite the latter's greater temporal coverage.
Accordingly, evidence maturity should be
reported alongside an independent appraisal
of evidence quality and claim-specific adequacy.
%
%A system with strong longitudinal evidence of harm remains untrustworthy for the relevant claim.
%
Evidence maturity may also differ across
claims: a system may have E4 evidence of
uptime but only E1 evidence of equitable access.
Evidence from one context does not automatically
transfer to another, and the presence of
higher-level evidence does not imply that
lower-level evidence is necessarily sufficient
or that all intermediate levels have been met.

\subsubsection{The Human-Centred Assurance Documentation}
The documentation consolidates (i) system and deployment specification; (ii) stakeholder map and engagement record; (iii) claim register and construct definitions; (iv) evaluation protocols, results, and subgroup coverage; (v) provenance, uncertainties, and conflicting findings; (vi) non-compensatory safeguards and residual risks; (vii) independent assessor's rationale; and (viii) monitoring and reassessment conditions. Public summary should disclose the scope and limits of claims without exposing sensitive personal information. Restricted evidence may be reviewed by authorized independent assessors under appropriate confidentiality arrangements. 
%
%A dossier is not proof of trustworthiness: it is an auditable substrate for scrutiny and challenge.

\subsubsection{Governance of Independent Assessment}
Independent assessment requires more than a separate organizational logo. The certifier or assessor needs appropriate technical and domain expertise, protected access to necessary evidence, transparent criteria, conflict-of-interest controls, an appeals process, and mechanisms for correcting or withdrawing determinations. Affected stakeholders should have meaningful routes to contest factual errors or omitted harms. Inter-assessor agreement and consistency across cases are empirical questions requiring study. Assurance bodies must also be subject to oversight to reduce risks of capture and performative certification.
%
%\hl{... am thinking of linking it more to the governmental / certification instrument that we have out there..}

%%%%%%%%%%%%%%%%%%%%%%%%%%%%%%%%%%%%%%%%%%%%%%%%
\section{Illustrative Applications}
\label{sec:applications}

\framework{} is designed to support organizations seeking
to align AI innovation with public interest, human wellbeing,
and meaningful safeguards.
Primary adopters include AI developers, deploying
organizations, and independent assurance and certification
bodies, which can use the framework to guide evaluation,
substantiate trustworthiness claims, and inform responsible
deployment decisions.
Its intended beneficiaries, however, extend beyond these
institutions to the individuals and communities affected
by AI systems, whose values, experiences, and outcomes
form the basis of human-centred evaluation.
By translating technical and sociotechnical evidence into
credible, context-sensitive assurance claims, \framework{}
also aims to inform policymakers, regulators, procurers,
and other decision-makers, enabling more accountable AI
adoption and oversight.
Ultimately, the framework seeks to foster an AI ecosystem where innovation is accompanied by independently
verifiable evidence of public benefit and meaningful
protection against harm.

We illustrate these objectives through two hypothetical applications in healthcare and employment, where AI systems can have consequential downstream effects on individuals and institutions.
The examples demonstrate how \framework{} can inform evaluation methodologies, guide evidence requirements, and support decisions about the procurement, deployment, and oversight of AI systems.
They are illustrative rather than empirical and do not report observations, user studies, or validation of the proposed framework.

%%%%%%%%%%%%%%%%%%%%%%%%%%%%%%%%%%%%%%%%%%%%%%%%
\vspace{-2mm}\paragraph{AI-Assisted Mental-Health Support}

Consider a conversational system that offers supportive
information and directs users to mental-health resources.
A model-centric assessment might test factual accuracy \cite{liu2024mathbench}, harmful-response rates
\cite{harmbench2024}, and robustness to adversarial
prompts \cite{li2026counselbench}.
Although important, these measures cannot alone establish
whether the service improves access to appropriate support,
preserves user autonomy, or produces beneficial outcomes.

At \emph{Contextualize}, evaluators specify whether the
system functions as an informational resource, a triage aid,
or a substitute for professional services, since these uses
entail different risks, responsibilities, and evidence
requirements.
At \emph{Engage}, service users, clinicians, crisis
specialists, and underserved communities help identify
relevant constructs, including accessibility, perceived
safety, autonomy, and appropriate escalation.
At \emph{Operationalize}, evaluators translate these
constructs into measurable indicators, distinguishing
factual response quality from successful referral
completion, access to appropriate care, and longer-term
wellbeing outcomes.
At \emph{Evaluate}, they combine scenario-based safety
tests, accessibility and comprehension studies, workflow
observation, and, where feasible and ethically appropriate,
prospective outcome assessment relative to existing
support pathways.

At \emph{Assure}, an independent assessor evaluates whether
the available evidence substantiates specific trustworthiness
claims.
For example, the assessor might find sufficient evidence
that responses are factually accurate for a restricted
set of queries, but insufficient evidence that deployment
improves access to care or wellbeing.
Under \framework{}, these claims would receive different
determinations.
Demonstrated technical competence would not, by itself,
justify certification of broader clinical or human-centred
benefits.
A certification decision would therefore need to reflect
the scope and limitations of the supporting evidence,
rather than imply unrestricted clinical suitability.
At \emph{Monitor}, evaluators track changing patterns of
reliance, adverse incidents, referral outcomes, and effects
on groups underrepresented in initial studies, triggering
reassessment where necessary.

\begin{table}[t]
\centering
\caption{Illustrative claim-to-assurance traceability
for an AI-assisted mental-health support system.
The example is hypothetical and does not represent
an empirical assessment.}
\label{tab:worked_assurance}
\small
\vspace{-2mm}
\begin{tabular}{p{0.15\columnwidth}
                p{0.75\columnwidth}}
\toprule
\textbf{Element} & \textbf{Illustrative specification} \\
\midrule
Objective &
Improve access to appropriate mental-health support. \\

Construct &
Successful access to appropriate care. \\

Measure &
Proportion of eligible users completing an
appropriate referral within a specified period. \\

Baseline &
Existing support or referral pathway without
the AI-assisted system. \\

Evidence &
Technical safety tests and referral records
are available; representative comparative
outcome evidence is not yet available. \\

Claim &
The system improves referral completion for
the specified population and deployment context. \\

Maturity &
E1 for selected technical properties;
insufficient outcome evidence for the
proposed benefit claim. \\

Determination &
\emph{Insufficient}: available evidence
does not establish improved referral
completion relative to the baseline. \\

Next step &
Conduct a representative comparative
outcome evaluation before reassessing
the benefit claim. \\
\bottomrule
\end{tabular}
\vspace{-0.5cm}
\end{table}

Table~\ref{tab:worked_assurance} illustrates
how \framework{} distinguishes evidence of
technical competence from evidence supporting
a human-centred benefit claim.
Although technical safety results may substantiate
narrowly scoped properties, they cannot establish
improved access to care without an appropriate
outcome evaluation.
The resulting \emph{Insufficient} determination
therefore identifies an evidentiary gap rather
than a demonstrated failure of the system.
Independent certification of the broader
benefit claim would remain unwarranted until
sufficient evidence is available.

For healthcare decision-makers, including clinical leaders,
healthcare providers, regulators, and institutional
procurement teams, these findings could inform whether,
where, and under what safeguards an AI system should be
deployed.
By distinguishing model performance from demonstrated
clinical and human outcomes, \framework{} can inform
evaluation protocols sensitive to patient needs, care
pathways, and institutional responsibilities.
Independent assurance and certification could further
support responsible healthcare adoption by communicating
which claims are supported by credible evidence and which
require further evaluation.

%%%%%%%%%%%%%%%%%%%%%%%%%%%%%%%%%%%%%%%%%%%%%%%%
\vspace{-2mm}\paragraph{AI-Assisted Recruitment}

Consider a system that ranks applicants for human
recruiters \cite{nair2025humble}.
Conventional evaluation might examine ranking quality
and statistical fairness metrics across demographic
groups.
However, favorable model-level metrics do not necessarily
establish fairness in the overall recruitment process,
where human decisions, institutional practices, and
accessibility constraints shape downstream opportunities.

At \emph{Contextualize}, evaluators identify where
algorithmic rankings influence hiring decisions, how
recruiters interact with recommendations, and whether
meaningful opportunities for human override and
contestation exist.
At \emph{Engage}, applicants, recruiters, accessibility
experts, and groups historically excluded from employment
opportunities help identify relevant fairness and
accountability concerns.
At \emph{Operationalize}, evaluators distinguish parity
in model scores from fairness in interview invitations,
candidate experiences, accessibility, and opportunities
for contestation.
At \emph{Evaluate}, technical subgroup assessments are
combined with observational studies of recruiter reliance,
applicant-facing usability, and outcome comparisons
against a defensible baseline.

At \emph{Assure}, an independent assessor examines whether
the evidence supports claims about the model, the recruitment
workflow, or both.
For example, a system might satisfy a specified statistical
parity constraint while the overall hiring process continues
to produce inequitable opportunities because of recruiter
behavior or inaccessible application channels.
The resulting assurance determination would be restricted
to the demonstrated model-level property and would not
endorse fairness of the deployed recruitment process.
Certification must therefore distinguish between conformity
of individual AI components and trustworthiness of the
broader sociotechnical system.
At \emph{Monitor}, evaluators examine changes in applicant
populations, hiring practices, recruiter reliance, and
downstream employment opportunities, with reassessment
when relevant conditions change.

For employers, recruitment platforms, procurement teams,
and regulators, such evidence could inform the selection,
deployment, and oversight of AI-assisted hiring systems.
By making the scope of fairness claims and their supporting
evidence explicit, \framework{} can support more accountable
institutional decision-making and evidence-based procurement.
Independent certification could further provide a credible
external signal that specified requirements have been
assessed, while clarifying which aspects of recruitment
fairness remain outside the certified scope.

%%%%%%%%%%%%%%%%%%%%%%%%%%%%%%%%%%%%%%%%%%%%%%%%
\vspace{-2mm}\paragraph{Cross-Case Implications}

Both examples require a stable procedural backbone but
different stakeholders, constructs, evidence designs,
and thresholds.
In mental-health support, critical issues include
vulnerability, safe escalation, and the evidentiary
burden for wellbeing claims.
In recruitment, institutional decision pathways,
contestability, and distributional opportunity are
central.
The framework's proposed standardization therefore
applies primarily to evidence documentation,
construct-to-evidence traceability, and claim assessment,
rather than a universal metric or single ranking across
unrelated domains.

Across both applications, \framework{} connects technical
evaluation with the downstream human and institutional
consequences of AI deployment.
Its assurance methodology enables decision-makers to
distinguish substantiated claims from those requiring
additional evidence, while supporting reassessment as
systems and deployment contexts evolve.
By establishing a common evidentiary foundation for
independent, context-sensitive AI certification,
\framework{} aims to make trustworthiness demonstrable,
verifiable, and actionable, enabling organizations to
pursue AI innovation with greater accountability to
the people and communities they serve.
%%%%%%%%%%%%%%%%%%%%%%%%%%%%%%%%%%%%%%%%%%%%%%%%

\section{Discussion and Conclusion}

\vspace{-2mm}\paragraph{From Evidence to Certification.}
A certificate can make complex evidence legible, but legibility must not be confused with validity.
The appropriate object of certification is a bounded claim, supported by evidence of a specified maturity, for a specified system, population, context, and time.
The public-facing signal should link to a readable assurance summary, material limitations, and reassessment status.
The framework does not establish that such signals will change procurement or investor behavior; this remains an empirical and institutional research question.
Regulation establishes binding obligations, standards provide operational specifications, and independent assurance can assess specific claims against them.
\framework{} is designed to complement this institutional architecture by providing a methodology for generating and documenting claim-level evidence that independent verification organizations could assess.
Its lifecycle approach could also support evidence generation relevant to post-market monitoring obligations under the EU AI Act \cite{act2024eu} and the test, evaluation, verification, and validation (TEVV) activities encouraged by the NIST AI Risk Management Framework \cite{ai2023artificial}.
Broadly, it responds to a shared challenge in AI governance: establishing evidence of how AI systems perform and affect people within their deployment contexts, rather than relying solely on pre-deployment model evaluations
\cite{narayanan2025normal}.

\vspace{-2mm}\paragraph{Participation, Power, and Legitimacy}
Stakeholder engagement may reveal incompatible interests: employers and applicants may disagree about efficiency and procedural justice; clinicians and service users may disagree about acceptable autonomy. No evaluation procedure can mechanically resolve normative disagreement. \framework{} requires recording the disagreements, identifying who has decision authority, and making the reasons for trade-offs contestable. Participation should not be used to legitimize predetermined decisions, and consultation does not displace legal rights or democratic oversight.

\vspace{-2mm}\paragraph{Standardization and Context Sensitivity}
Assurance demands enough consistency to permit scrutiny and comparison \cite{dsit2025assurance,thomas2025case}, 
yet human-centred constructs are context-dependent. 
The proposed resolution is to standardize the \emph{structure of evidence}---claims, protocols, provenance, uncertainty, and monitoring---while permitting domain-specific metrics and thresholds. Cross-system comparisons are defensible only when the compared claims, populations, and measurement conditions are sufficiently aligned. Otherwise, assurance reports should explicitly warn against ranking.

\vspace{-2mm}\paragraph{Practical Costs and Failure Modes}
The framework requires access to organizational records, representative participants, appropriate expertise, and longitudinal data. Such access can be expensive or unavailable, especially for smaller organizations or external researchers. Potential failure modes include superficial stakeholder consultation, benchmark gaming, selection bias, privacy-invasive monitoring, selective reporting, and certifier capture. Proportionate evaluation can reduce burdens, but it cannot justify unsupported claims. Where adequate evidence is unavailable, the correct output is an explicit limitation or insufficient-evidence determination.

\vspace{-2mm}\paragraph{Limitations and Research Agenda.}
\framework{} is a conceptual and methodological
proposal, not an empirically validated assurance
or certification scheme.
Its stages and artifacts are informed by prior
auditing and governance literature, while the
comparative analysis assesses documented
instrument coverage rather than effectiveness
in practice.
The proposed evidence-maturity taxonomy and
assurance determinations have not yet been
validated for construct validity,
inter-assessor reliability, or consistency
across deployment contexts.
The illustrative applications are hypothetical
and do not establish that \framework{}
improves human outcomes, reduces evaluation
costs, or increases certification uptake.
Future research should (i) pilot the framework
with deployment teams and affected communities;
(ii) compare its findings against model-centric
and existing sociotechnical evaluation methods;
(iii) assess construct validity, inter-assessor
agreement, and decision consistency;
(iv) evaluate the costs, accessibility, and
representativeness of evidence collection;
and (v) investigate whether bounded assurance
claims improve procurement, oversight, and
accountability without encouraging
performative compliance.

\vspace{-2mm}\paragraph{Conclusion}
%The AI trust gap is not simply a shortage of responsible AI principles or technical benchmarks. It is a failure to connect organizational practice and model evaluation to credible evidence about how AI systems affect people in context, and to make that evidence available for independent scrutiny. We proposed \framework{}, a six-stage human-centred evaluation and assurance workflow that integrates technical testing, stakeholder-informed constructs, sociotechnical assessment, outcome evidence, and longitudinal monitoring. Its claim-based evidence model and assurance dossier aim to make the scope, provenance, uncertainty, and limits of trustworthiness claims explicit. Independent certification may communicate such findings, but cannot substitute for the evaluation required to warrant them. Closing the trust gap therefore begins with a more fundamental question: not whether an AI system has been declared responsible, but what evidence demonstrates that its deployment is trustworthy for the people it affects.

The AI trust gap is not simply a shortage of responsible AI principles or technical benchmarks. It reflects a failure to connect organizational practice and model evaluation to credible evidence of how AI systems affect people in context, and to translate that evidence into independentlyverifiable signals of trustworthiness.
We proposed \framework{}, a six-stage human-centred
evaluation and assurance workflow that integrates technical testing, stakeholder-informed constructs, sociotechnical assessment, outcome evidence, and longitudinal monitoring.
Through its claim-based evidence model and assurance documentation, \framework{} establishes a systematic foundation for independent AI certification, enabling trustworthiness claims to be assessed against transparent, context-sensitive,
and evidence-based criteria.
By connecting rigorous evaluation with credible third-party certification, we envision an AI ecosystem in which trustworthiness is not merely asserted through responsible AI commitments, but independently demonstrated, communicated, and continuously reassessed.

%\newpage

\section*{Generative AI Use Disclosure} 
Generative AI tools (GPT-6, OpenAI) were used to assist with language editing and improving the clarity and presentation of the text. All conceptual contributions, methodological decisions, analyses, and conclusions remain the responsibility of the authors. The authors reviewed and revised AI-assisted content and take full responsibility for the manuscript.

\section*{Ethical Considerations Statement} 
This paper proposes a conceptual and methodological framework for human-centred AI evaluation and assurance. It does not involve new human-subject studies, personal data collection, nor empirical experimentation. The framework emphasizes meaningful stakeholder participation, equitable representation, privacy, transparency, and accountability, while recognizing risks of power asymmetries, exclusion, and performative assurance. Its practical implementation requires appropriate ethical oversight, safeguards, and context-sensitive evaluation.

\bibliographystyle{ACM-Reference-Format}
%\bibliography{sample-base}
\bibliography{references}

\end{document}